\documentclass[11pt,a4paper]{article}

\newif\ifjhep
\IfFileExists{jheppub.sty}{\jheptrue}{\jhepfalse}

\ifjhep
  \usepackage{jheppub}
\else
  \usepackage[a4paper,margin=2.5cm]{geometry}
  \usepackage[colorlinks=true,linkcolor=blue,citecolor=blue,urlcolor=blue]{hyperref}
  \makeatletter
  \def\jhep@affils{}\def\jhep@emails{}\def\jhep@keywords{}\def\jhep@abs{}
  \newcommand{\affiliation}[1]{\g@addto@macro\jhep@affils{{\small\itshape #1}\par}}
  \newcommand{\emailAdd}[1]{\g@addto@macro\jhep@emails{\texttt{#1}}}
  \newcommand{\keywords}[1]{\gdef\jhep@keywords{#1}}
  \renewcommand{\abstract}[1]{\gdef\jhep@abs{#1}}
  \renewcommand{\maketitle}{%
    \begin{center}
      {\LARGE\bfseries \@title\par}\vspace{1.2em}
      {\large \@author\par}\vspace{0.8em}
      \jhep@affils\vspace{0.4em}
      {\small E-mail: \jhep@emails\par}
    \end{center}
    \vspace{1em}
    \noindent\textbf{Abstract.} \jhep@abs\par\vspace{0.6em}
    \noindent\textbf{Keywords:} \jhep@keywords\par
    \vspace{1em}\hrule\vspace{1em}}
  \makeatother
\fi

\usepackage{amsmath,amssymb,amsthm,booktabs}

\newtheorem{proposition}{Proposition}[section]
\newtheorem{lemma}[proposition]{Lemma}
\newcommand{\lh}{\hat\lambda}
\newcommand{\tr}{\operatorname{tr}}
\newcommand{\ext}{\operatorname*{ext}}
\newcommand{\TTb}{T\bar T}

\title{Massive gravity for Courant--Hilbert deformations}

\author[a, b]{H. Babaei-Aghbolagh,}
\author[a, b]{Song He}
\emailAdd{hosseinbabaei@nbu.edu.cn}
\emailAdd{hesong@nbu.edu.cn}

\affiliation[a]{Institute of Fundamental Physics and Quantum Technology, \& School of Physical Science and Technology, Ningbo University, Ningbo, Zhejiang 315211, China}
\affiliation[b]{Zhejiang Key Lab of Extreme Universe, Ningbo University, Ningbo 315211, China}

\abstract{We construct auxiliary-metric actions for one-scale Courant--Hilbert deformations of two-dimensional sigma models and four-dimensional Maxwell theory. Normalizing the curvature of the auxiliary potential at the vacuum puts the generalized Born--Infeld, logarithmic and exponential models in a common family $w_n$. The identity $w_n''-w_n'=e^{-nx}$ gives strict convexity in the eigenvalue-ratio variable and, for $\hat\lambda>0$ and $\gamma\geq0$, implies causality on the physical branch. We derive the corresponding zweibein potentials and weak-field stress-tensor flows. For a non-null Maxwell field, the projector onto its Lorentzian stress-tensor eigenplane gives the four-dimensional Courant--Hilbert action. This projector is a saddle at fixed nonunit eigenvalue ratio. When the Ricci tensor and the relative metric share two doubly degenerate eigenplanes, eliminating the metric gives a Palatini action through a two-variable Legendre transform. A unimodular parent recovers the root-$\TTb$ action as the irrelevant coupling vanishes. A generalized Eddington-inspired Born--Infeld parent yields a second family of causal potentials with an explicit Palatini dual on the branch connected to the vacuum.}


\begin{document}
\maketitle
\ifjhep\else\tableofcontents\vspace{1em}\hrule\fi

%=====================================================================
\section{Introduction}
\label{sec:intro}

The $\TTb$ deformation \cite{Zamolodchikov:2004ce,Smirnov:2016lqw,Cavaglia:2016oda} is an irrelevant deformation of two-dimensional quantum field theory for which the finite-volume energy levels obey a closed flow equation. See \cite{Jiang:2019epa,He:2025ppz} for reviews. A central feature is its geometric character. The deformed theory can be described as the seed theory coupled to flat-space Jackiw--Teitelboim-like gravity \cite{Dubovsky:2017cnj,Dubovsky:2018bmo}, as a random geometry \cite{Cardy:2018sdv}, as a field-dependent change of coordinates \cite{Conti:2018tca}, and as the coupling of the seed to two-dimensional ghost-free massive gravity \cite{Tolley:2019nmm,deRham:2010kj,Hinterbichler:2012cn}. In the latter formulation, an auxiliary zweibein $e$ couples to the matter, a reference zweibein $f$ defines the physical metric, and the two are tied together by a potential that depends on the relative matrix $e^{-1}f$.

Beyond $\TTb$, a rich family of stress-tensor flows has been studied. The marginal root-$\TTb$ deformation \cite{Rodriguez:2021tcz,Babaei-Aghbolagh:2022uij,Ferko:2022cix,Babaei-Aghbolagh:2022leo} commutes with $\TTb$ and preserves classical integrability \cite{Borsato:2022tmu}. In four dimensions the analogous flows generate Born--Infeld \cite{Born:1934gh} and ModMax \cite{Bandos:2020jsw} electrodynamics \cite{Babaei-Aghbolagh:2020kjg,Ferko:2022iru,Ferko:2023wyi,Babaei-Aghbolagh:2024uqp}. The massive-gravity picture was extended to the combined $\TTb$/root-$\TTb$ flow and to higher dimensions in \cite{Babaei-Aghbolagh:2024hti,Tsolakidis:2024wut}, and to metric flows coupled to dynamical gravity, with Ricci-based (Eddington-inspired Born--Infeld) duals and Ricci flows, in \cite{Conti:2022egv,Morone:2024ffm,Brizio:2024arr,Ran:2024vgl}. Holographic and semiclassical gravitational realizations of general stress-tensor flows were proposed in \cite{Ran:2025xyz,Li:2025emg,Adami:2025pqr,Xie:2026kek}.

A unifying framework for solvable flows in self-dual systems is provided by the Courant--Hilbert (CH) solution \cite{Courant:Hilbert} of the self-duality equation $\mathcal L_U\mathcal L_V=-1$. It was used by Russo and Townsend (RT) to classify causal self-dual nonlinear electrodynamics \cite{Russo:2024llm,Russo:2024xnh,Russo:2024ptw}, and was later reformulated with a scalar auxiliary field and a potential $W(\varphi)$ \cite{Russo:2025fuc,Kuzenko:2025gvn}. Root-$\TTb$ flows of these theories were studied in \cite{Babaei-Aghbolagh:2025cni}, and the CH construction has also been realized in four-dimensional Chern--Simons theory and for Yang--Baxter sigma models \cite{Fukushima:2025tlj,Fukushima:2026gan}. The same equation characterizes a large class of integrable deformations of the principal chiral model (PCM) \cite{Borsato:2022tmu,Babaei-Aghbolagh:2025uoz,Babaei-Aghbolagh:2025hlm}, closely related to auxiliary-field sigma models \cite{Ferko:2024ali,Bielli:2024ach,Baglioni:2025tsc,Ferko:2026eci,Baglioni:2026rdh}. Exact autonomous stress-tensor generators for one-scale CH families were derived in \cite{Babaei-Aghbolagh:2026gbr,Babaei-Aghbolagh:2026exb,Pezhman:2026dsr,Pezhman:2026sby}.

The gravitational counterpart of a \emph{generic} CH deformation was constructed only recently by Fukushima, Kurihara, Matsumoto and Yoshida (FKMY) \cite{Fukushima:2026znr}. They consider a two-dimensional massive-gravity action given by an arbitrary function $\Omega(y)$ of the eigenvalue ratio $y$ of the relative zweibein. A $2\times2$ spectral decomposition of $e^{-1}f$ then reduces the on-shell action to the RT form of the CH flow. A complementary auxiliary-metric (Beltrami) description of the same family was given in \cite{Baglioni:2026mii}. FKMY left open the four-dimensional extension, the role of causality, and the inclusion of dynamical gravity.

Our starting point is the Legendre transform of the CH function. We normalize its auxiliary potential $w(x)$ by $w(0)=w'(0)=0$ and $w''(0)=1$, where $x$ measures displacement from the vacuum. In this normalization the $q$-deformed models take the form
\begin{equation}
w_n(x)=\frac{n e^{x}+e^{-nx}-(1+n)}{n(1+n)},\qquad n=\frac{q}{1-q}.
\label{eq:intro-family}
\end{equation}
Generalized Born--Infeld corresponds to $n=1$ and the no-$\tau$-maximum model to $n=-3$. The removable limits $n=0,-1$ give the logarithmic and exponential potentials. Pure ModMax, at $q=1$, has a fixed auxiliary field and requires a separate treatment. Sections~\ref{sec:setup} and~\ref{sec:family} give the construction. Sections~\ref{sec:2d} and~\ref{sec:flow} derive the zweibein actions, solve the auxiliary equation for representative models and give the first three stress-tensor flow coefficients for general $n$.

In four dimensions we restrict the relative vierbein to two positive eigenvalues, each of multiplicity two. For non-null Maxwell matter, choosing the Lorentzian eigenplane of the Maxwell stress tensor gives a stationary projector. Its reduced Lagrangian has the same dependence on $\sigma=(\alpha_t/\alpha_s)^{d/2}$ as the two-dimensional sigma model (section~\ref{sec:4d}). Section~\ref{sec:causal} relates the RT inequalities to convexity of $\Omega(\sigma)$ and compares the auxiliary and physical light cones.

Finally, we couple the system to Einstein gravity in Palatini form. In the sector where the relative metric and the mixed Ricci tensor share two doubly degenerate eigenspaces, the choice of bimetric parent determines the curvature dependence of the dual action (section~\ref{sec:palatini}). A unimodular constraint gives a one-variable variational formula and the root-$\TTb$ limit. A different parent gives a closed determinant formula for the even potentials $w_\beta(x)=\cosh x-1+\beta(\cosh(x/2)-1)^2$, which are causal for $\beta\geq0$ at zero marginal coupling. Appendix~\ref{app:exp} derives the weak-curvature expansion of the unimodular action.

%=====================================================================
\section{Courant--Hilbert deformations and massive gravity}
\label{sec:setup}

\subsection{Courant--Hilbert and Russo--Townsend formulations}

For a principal chiral model with Maurer--Cartan currents $j_\pm$, Lagrangians depending on $P_1=-\tr[j_+j_-]$ and $P_2=\tfrac12(\tr[j_+j_+]\tr[j_-j_-]+P_1^2)$ admit a PCM-type Lax connection if and only if, in the variables $u,v=\tfrac14(\sqrt{2P_2-P_1^2}\mp P_1)\ge0$,
\begin{equation}
\mathcal L_u\,\mathcal L_v=-1
\label{eq:selfdual}
\end{equation}
\cite{Babaei-Aghbolagh:2025uoz,Babaei-Aghbolagh:2025hlm}. The same equation, with $(U,V)=\tfrac12(\sqrt{S^2+P^2}\mp S)$, characterises self-dual nonlinear electrodynamics in four dimensions \cite{Gaillard:1981rj,Gibbons:1995cv,Russo:2024llm}. Below we write $(U,V)$ in both cases. The CH solution of \eqref{eq:selfdual} is \cite{Courant:Hilbert,Russo:2024llm}
\begin{equation}
\mathcal L=\ell(\tau)-\frac{2U}{\dot\ell(\tau)},\qquad \tau=V+\frac{U}{\dot\ell(\tau)^2},
\label{eq:CH}
\end{equation}
with $\ell(0)=0$. The free theory has $\ell=\tau$ and $\mathcal L=V-U$. The RT causality conditions are $\dot\ell\ge1$ and $\ddot\ell\ge0$ \cite{Russo:2024xnh}. On a branch where $\dot\ell$ is invertible, the Legendre transform
\begin{equation}
\Omega(y)=y\tau-\ell(\tau),\qquad y=\dot\ell(\tau),\qquad \Omega'(y)=\tau,
\label{eq:Legendre}
\end{equation}
gives the RT auxiliary-field form \cite{Russo:2025fuc}
\begin{equation}
\mathcal L=yV-\frac{U}{y}-\Omega(y),\qquad \Omega'(y)=V+\frac{U}{y^2},
\label{eq:RT}
\end{equation}
where the second equation is the equation of motion of $y$ and reproduces the constraint in \eqref{eq:CH}. In terms of $\varphi=\ln y$ and $W(\varphi)=\Omega(e^\varphi)$, \eqref{eq:RT} reads $\mathcal L=-e^{-\varphi}U+e^{\varphi}V-W(\varphi)$. The same potential is the Legendre-transformed interaction function of auxiliary-field sigma models in the $\mu$-frame, with $y=(1+\mu)/(1-\mu)$ and $H(\mu)=-\Omega(y)$ \cite{Baglioni:2025tsc}.

\subsection{Massive gravity realisation}

FKMY \cite{Fukushima:2026znr} consider
\begin{equation}
I[\phi,e,f]=I_{\rm matter}[\phi,e]+I_{\rm grav}[e,f],\qquad
I_{\rm grav}=\int d^2x\,\det e\,B(A)=\int d^2x\,\det f\,\tilde B(A),
\label{eq:Imgr}
\end{equation}
with $A^\mu{}_\nu=(e^{-1})^\mu{}_af^a{}_\nu$, $g=e^T\eta e$, $h=f^T\eta f$, $\tilde B=B/\det A$, and the symmetric-zweibein condition $hA=A^Th$. Assuming two distinct positive eigenvalues, they write
\begin{equation}
A=\alpha_tK+\alpha_s(1-K),\qquad K^2=K,\quad \tr K=1,\qquad y=\frac{\alpha_t}{\alpha_s},
\label{eq:spec2}
\end{equation}
where $K$ projects onto the timelike eigenspace. For classically Weyl-invariant matter, the scale $\alpha=\alpha_s$ appears only in $\tilde B(\alpha,y)$. Evaluating $\tilde B$ on a stationary branch in $\alpha$ defines $-\Omega(y)$. When $\tilde B$ is scale independent, $\Omega=-\tilde B$ directly.

For a sigma model with positive-definite target metric $G_{IJ}$, introduce the mixed tensor
\[
X^\mu{}_\nu=h^{\mu\rho}G_{IJ}\partial_\rho\phi^I\partial_\nu\phi^J .
\]
On the branch with $y\ne1$ and distinct eigenvalues of $X$, the equation for $K$ is $[K,X]=0$. Its timelike and spacelike eigenlines have eigenvalues $-2V$ and $2U$, respectively. Thus $-\tfrac12\tr[(yK+y^{-1}(1-K))X]=yV-U/y$, giving \eqref{eq:RT}. The physical metric is $h$ and $e$ is auxiliary. In two dimensions the quadratic potential coefficient carries no propagating graviton degree of freedom. For $\TTb$, Tolley's potential $\frac{1}{2\lambda}\epsilon\epsilon(e-f)(e-f)$ \cite{Tolley:2019nmm} depends on $\alpha$ and reduces to $\Omega_{\TTb}=(1-y)^2/(4\lambda y)$.

\subsection{One-scale families and normalisation}

Let $\lambda$ be the dimensionful coupling and $\gamma$ the marginal coupling. We take the one-scale CH function of \cite{Babaei-Aghbolagh:2026exb} with $a_1\ne0$,
\begin{equation}
\ell(\tau)=\frac{1}{\lambda}f(\zeta),\qquad \zeta=e^\gamma\lambda\tau,\qquad f(\zeta)=\zeta+a_1\zeta^2+a_2\zeta^3+\dots
\end{equation}
With $\hat y\equiv e^{-\gamma}y=f'(\zeta)$, \eqref{eq:Legendre} gives $\Omega=\lambda^{-1}\omega(\hat y)$, where $\omega(\hat y)=\hat y\zeta-f(\zeta)$ and $\omega'(\hat y)=\zeta$. Since $\omega(e^x)=x^2/(4a_1)+\mathcal O(x^3)$, we normalise
\begin{equation}
\boxed{\begin{gathered}
\Omega(y)=\frac{w(\ln y-\gamma)}{\lh},\qquad w(x)=2a_1\,\omega(e^x),\qquad \lh=2a_1\lambda,\\
w(0)=w'(0)=0,\qquad w''(0)=1.
\end{gathered}}
\label{eq:norm}
\end{equation}
Set $x=\ln y-\gamma$. At fixed $U,V,\gamma$, the stationarity equation gives $x=\lh(e^\gamma V+e^{-\gamma}U)+\mathcal O(\lh^2)$. Substitution gives
\begin{equation}
\mathcal L=e^\gamma V-e^{-\gamma}U+\frac{\lh}{2}(e^\gamma V+e^{-\gamma}U)^2+\mathcal O(\lh^2).
\end{equation}
At $\gamma=0$ the leading interaction is $\lh(U+V)^2/2$. Comparing with $\Omega_{\TTb}$ gives $\lambda_F=\lh/2$ in the convention of \cite{Fukushima:2026znr}. The marginal coupling shifts the minimum of the potential to the vacuum ratio $y_0=e^\gamma$. This normalisation was used for four-dimensional electrodynamics in \cite{Pezhman:2026dsr,Pezhman:2026gbv}.

%=====================================================================
\section{A unified family of one-scale deformations}
\label{sec:family}

\begin{proposition}
\label{prop:family}
Under the normalization \eqref{eq:norm}, the $q$-deformed CH functions $f_q(\zeta)=1-(1-\zeta/q)^q$ \cite{Russo:2024xnh,Babaei-Aghbolagh:2025hlm} give
\begin{equation}
w_n(x)=\frac{n\,e^{x}+e^{-nx}-(1+n)}{n(1+n)},\qquad n=\frac{q}{1-q},\qquad \lh=\frac{\lambda_q}{n}.
\label{eq:family}
\end{equation}
At fixed $\lh$, the logarithmic and exponential potentials are the continuous limits $n\to0$ and $n\to-1$.
\end{proposition}

\begin{proof}
For $f_q$ one has $a_1=(1-q)/(2q)$ and $f_q'=(1-\zeta/q)^{q-1}=\hat y$, so $\zeta=q(1-\hat y^{1/(q-1)})$ and $\omega=q\hat y-(q-1)\hat y^{q/(q-1)}-1$. Setting $\hat y=e^x$, $2a_1=1/n$ and $q/(q-1)=-n$ gives \eqref{eq:family}. As $n\to0$, $w_n\to e^x-x-1$, which follows directly from $f=-\ln(1-\zeta)$ ($a_1=\tfrac12$). As $n\to-1$, $w_n\to(x-1)e^x+1$, which follows from $f=1-e^{-\zeta}$ ($a_1=-\tfrac12$, so $\lh=-\lambda$).
\end{proof}

\begin{table}[t]
\centering
\small
\setlength{\tabcolsep}{4pt}
\begin{tabular}{@{}lcccccc@{}}
\toprule
model & $f(\zeta)$ & $q$ & $n$ & $w_n(x)$ & $\lh$ & causal for\\ \midrule
generalised Born--Infeld & $1-\sqrt{1-2\zeta}$ & $\tfrac12$ & $1$ & $\cosh x-1$ & $\lambda$ & $\lambda>0$\\
logarithmic & $-\ln(1-\zeta)$ & $\to0$ & $\to0$ & $e^x-x-1$ & $\lambda$ & $\lambda>0$\\
no-$\tau$-maximum & $\tfrac23[(1+\zeta)^{3/2}-1]$ & $\tfrac32$ & $-3$ & $\tfrac16(e^{3x}-3e^x+2)$ & $\lambda_{\rm NM}/2$ & $\lambda_{\rm NM}>0$\\
exponential & $1-e^{-\zeta}$ & $\to\infty$ & $\to-1$ & $(x-1)e^x+1$ & $-\lambda$ & $\lambda<0$\\
ModMax & $\zeta$ & $1$ & $\pm\infty$ & --- & --- & $\gamma\ge0$\\ \bottomrule
\end{tabular}
\caption{The family \eqref{eq:family} and its conformal endpoint. The coupling signs refer to the real branch connected to the vacuum, with $\gamma\ge0$. For the no-$\tau$-maximum model $\lambda_q=-\tfrac32\lambda_{\rm NM}$. At $q=1$ and fixed $\lambda_q$, pure ModMax has $\ddot\ell=0$ and $y=e^\gamma$ is fixed. The normalisation \eqref{eq:norm} is singular at this endpoint.}
\label{tab:family}
\end{table}

Table~\ref{tab:family} gives representative models. All non-degenerate causal members have $\lh>0$, including the $q>1$ branch, for which $\lambda_q<0$ \cite{Babaei-Aghbolagh:2026exb}.

\begin{lemma}
\label{lem:causal}
For all finite $n$ and $x>0$,
\begin{equation}
w_n''-w_n'=e^{-nx}>0,\qquad w_n'=\frac{e^x-e^{-nx}}{1+n}>0,
\label{eq:wcausal}
\end{equation}
where $w_{-1}'=xe^x$ by continuity. The ratio $r\equiv w_n/w_n'$ satisfies $0<r<1-e^{-x}<1$.
\end{lemma}

\begin{proof}
Differentiating \eqref{eq:family} gives $e^{-x}w'_n(x)=\int_0^x e^{-(1+n)s}\,ds>0$, including both limiting cases. For the upper bound, set $h=(1-e^{-x})w'-w$. Then $h(0)=0$ and $h'=(1-e^{-x})(w''-w')>0$ for $x>0$.
\end{proof}

For $\lh>0$, the identity gives $\Omega''(y)=(w''-w')/(\lh y^2)>0$ and hence $\ddot\ell=1/\Omega''(y)>0$. On the real branch connected to the vacuum, $\tau=\Omega'(y)\ge0$ implies $x\ge0$. The second condition, $\dot\ell=e^{\gamma+x}\ge1$, then holds throughout this branch precisely when $\gamma\ge0$ \cite{Russo:2024xnh,Russo:2025fuc}. Section~\ref{sec:causal} gives the geometric interpretation.

%=====================================================================
\section{Massive-gravity potentials in two dimensions}
\label{sec:2d}

\subsection{Potentials and zweibein actions}

For Weyl-invariant matter we can choose a scale-independent gravitational potential $\tilde B=-\Omega(y)$. Its action is
\begin{equation}
I_{\rm grav}=-\int d^2x\,\det f\,\Omega(y)=-\int d^2x\,\det e\,\alpha_t\alpha_s\,\Omega\Big(\frac{\alpha_t}{\alpha_s}\Big).
\label{eq:Igrav2}
\end{equation}
On the causal branch $y\ge e^\gamma\ge1$, the timelike eigenvalue is the larger one away from degeneracy. Thus $y^{\pm1}=(\tr A\pm\Delta)^2/(4\det A)$ with $\Delta=\sqrt{(\tr A)^2-4\det A}$. Writing $\hat y=e^{-\gamma}y$, the potentials become
\begin{align}
\Omega_n&=\frac{n\hat y+\hat y^{-n}-(1+n)}{n(1+n)\lh},\label{eq:Omn}\\
\Omega_{\rm GBI}&=\frac{(1-\hat y)^2}{2\lh\hat y},\qquad
\Omega_{\log}=\frac{\hat y-1-\ln\hat y}{\lh},\qquad
\Omega_{\exp}=\frac{\hat y\ln\hat y-\hat y+1}{\lh},\\
\Omega_{\rm NM}&=\frac{(\hat y-1)^2(\hat y+2)}{6\lh}
=\frac{(\alpha_t-\alpha_s)^2(\alpha_t+2\alpha_s)}{3\lambda_{\rm NM}\,\alpha_s^3}\quad(\gamma=0).
\end{align}
For generalised Born--Infeld at $\gamma=0$, $\alpha_t\alpha_s\Omega=(\alpha_t-\alpha_s)^2/(2\lh)$, and
\begin{equation}
I^{\rm GBI}_{\rm grav}=-\frac{1}{2\lh}\int d^2x\,\det e\,\Big[(\tr A)^2-4\det A\Big].
\label{eq:IGBI}
\end{equation}
For $\gamma=0$ this is the generalized Born--Infeld model of \cite{Conti:2018jho}. The action is polynomial in $A$ and invariant under $e\to ce$, unlike $\det(e-f)$ \cite{Tolley:2019nmm}.

\subsection{A scale-dependent parent with marginal coupling}

The combined $\TTb$/root-$\TTb$ potential of \cite{Babaei-Aghbolagh:2024hti} reads, in our notation,
\begin{equation}
\tilde B(\alpha,y)=\frac{(\alpha y-e^{\gamma/2})(\alpha-e^{-\gamma/2})}{\lambda\,\alpha^2y}.
\end{equation}
It is stationary in $\alpha$ at $\alpha_*=2/(ye^{-\gamma/2}+e^{\gamma/2})$, where
\begin{equation}
-\tilde B(\alpha_*,y)=\frac{(1-\hat y)^2}{4\lambda\hat y}=\Omega_{\rm GBI}\big|_{\lh=2\lambda}.
\label{eq:parent2d}
\end{equation}
Hence the action of \cite{Babaei-Aghbolagh:2024hti} is an $\alpha$-dependent parent of the Weyl-invariant potential, including $\gamma$. In the gravitational language, the root-$\TTb$ coupling shifts the vacuum of the relative zweibein to an anisotropic configuration with $y_0=e^\gamma$. Parents are not unique: any $\tilde B(\alpha,y)$ whose $\alpha$-extremum is $-\Omega(y)$ describes the same deformed matter.

\subsection{On-shell auxiliary field}

At $\gamma=0$ the equation of motion in \eqref{eq:RT} becomes $\lh(yV+U/y)=w'(\ln y)$, i.e.\ for the family
\begin{equation}
(1+n)\,\lh\Big(yV+\frac{U}{y}\Big)=y-y^{-n}.
\end{equation}
For rational $n\ne-1$, this is algebraic after clearing powers of $y$. The positive roots connected to the vacuum give
\begin{align}
\text{GBI:}\quad & y_*=\sqrt{\frac{1+2\lh U}{1-2\lh V}},\qquad
\mathcal L=\frac{1-\sqrt{(1+2\lh U)(1-2\lh V)}}{\lh},\\
\text{log:}\quad & y_*=\frac{1+\sqrt{1+4\lh U(1-\lh V)}}{2(1-\lh V)},\qquad
\mathcal L=y_*V-\frac{U}{y_*}-\frac{y_*-1-\ln y_*}{\lh},\label{eq:logclosed}\\
\text{NM:}\quad & y_*^2=\tfrac12\Big[1+2\lh V+\sqrt{(1+2\lh V)^2+8\lh U}\Big],\qquad
\mathcal L=y_*V-\frac{U}{y_*}-\frac{y_*^3-3y_*+2}{6\lh}.
\end{align}
The logarithmic Lagrangian \eqref{eq:logclosed} is elementary in both the RT and CH variables. The Lambert function $W_{-1}$ enters when one expresses its flow generator in terms of stress-tensor invariants \cite{Babaei-Aghbolagh:2026exb}. For $\lh>0$ and $U,V\ge0$, the GBI and logarithmic roots require $2\lh V<1$ and $\lh V<1$, respectively. The no-$\tau$-maximum root exists for all $U,V\ge0$. For the exponential model the limiting equation is $\ln y=\lh(V+U/y^2)$, with solution $y_*=\exp[\lh V+\tfrac12 W_0(2\lh U e^{-2\lh V})]$.

%=====================================================================
\section{Stress-tensor flows and the inverse problem}
\label{sec:flow}

With indices raised by the physical metric $h$, the self-dual systems considered here obey $T_{\mu\nu}=\tau\dot\ell\,S_{\mu\nu}+(\ell-\tau\dot\ell)h_{\mu\nu}$, $S^\mu{}_\mu=0$ and $S_{\mu\nu}S^{\mu\nu}=d$ \cite{Babaei-Aghbolagh:2025hlm,Babaei-Aghbolagh:2026exb}. Thus $\tau\dot\ell=w'/\lh$ and $\ell-\tau\dot\ell=-w/\lh$. Therefore
\begin{equation}
\begin{gathered}
X\equiv T_{\mu\nu}T^{\mu\nu}=\frac{d\,(w'^2+w^2)}{\lh^2},\qquad
Y\equiv(T^\mu{}_\mu)^2=\frac{d^2w^2}{\lh^2},\\
r\equiv\frac{w}{w'}=-\frac{T^\mu{}_\mu}{\sqrt{dX-Y}},\qquad \frac{Y}{X}=\frac{d\,r^2}{1+r^2}.
\end{gathered}
\end{equation}
At fixed $U,V,\gamma$, stationarity removes the implicit derivative of $x$ from $\partial_{\lh}\mathcal L$. The explicit derivative gives $w/\lh^2$, hence
\begin{equation}
\partial_{\lh}\mathcal L=X\,\mathfrak F,\qquad \mathfrak F=\frac{w}{d\,(w'^2+w^2)},\qquad \mathfrak F(0)=\frac{1}{2d}.
\label{eq:flow}
\end{equation}
On any branch where $r(x)$ is invertible, $\mathfrak F$ is a function of $\rho=\sqrt{Y/X}$ alone, and the flow is autonomous.

\paragraph{Inverse problem.}
Conversely, $w'=w/r$ gives $d\ln w/dx=1/r$, and from \eqref{eq:flow}, $w=r^2/[d(1+r^2)\mathfrak F]$. Hence
\begin{equation}
x(r)=2\arctan r-\int_0^r t\,\frac{\mathfrak F'(t)}{\mathfrak F(t)}\,dt,\qquad
\frac{dx}{dr}=\frac{2}{1+r^2}-r\,\frac{\mathfrak F'}{\mathfrak F}.
\label{eq:inverse}
\end{equation}
Here $\mathfrak F$ is evaluated at $\rho=\sqrt{d}\,r/\sqrt{1+r^2}$, and primes in \eqref{eq:inverse} denote derivatives with respect to $r$. Since $dr/dx=1-rw''/w'$, the causality inequality $w''>w'$ gives $dr/dx<1-r$. On an increasing branch this is equivalent to $dx/dr>1/(1-r)$ for $0<r<1$ \cite{Pezhman:2026dsr}. For the family, with limiting values understood by continuity,
\begin{equation}
r_n(x)=\frac{n e^x+e^{-nx}-(1+n)}{n\,(e^x-e^{-nx})},\qquad r_{\rm GBI}=\tanh\frac x2,\qquad r_{\log}=\frac{e^x-x-1}{e^x-1}.
\end{equation}

\paragraph{Weak-field coefficients.}
To expand $\partial_{\lh}\mathcal L=X\sum_m\hat C_m\rho^m$, insert $w=\tfrac12x^2+(1-n)x^3/6+(1-n+n^2)x^4/24+\dots$ into \eqref{eq:flow}. The invariant ratio is $\rho=\sqrt d\,[x/2+(n-1)x^2/12+\mathcal O(x^3)]$. Reverting this series gives, for $d=2$,
\begin{equation}
\hat C_0=\frac14,\qquad \hat C_1=\frac{\sqrt2\,(n-1)}{6},\qquad \hat C_2=\frac{(2n+1)(n-7)}{72},
\label{eq:Chat}
\end{equation}
and $\hat C^{(d)}_m=(2/d)^{1+m/2}\hat C^{(2)}_m$. The coefficients in the original coupling are $C_m=2a_1\hat C_m$. This gives $(C_0,C_1,C_2)=(\tfrac14,-\tfrac{\sqrt2}{6},-\tfrac{7}{72})$ for the logarithmic model, $(\tfrac18,-\tfrac{\sqrt2}{3},\tfrac{25}{72})$ for the no-$\tau$-maximum model, and $C_2=-\frac{(q+1)(8q-7)}{72q(q-1)}$ for the $q$-family, in agreement with \cite{Babaei-Aghbolagh:2026exb}. Only $n=1$ has $\hat C_1=0$; generalised Born--Infeld is the only member whose flow is polynomial in $X,Y$, namely $\partial_{\lh}\mathcal L=\tfrac14(X-Y)$ in $d=2$.

%=====================================================================
\section{Four-dimensional self-dual electrodynamics}
\label{sec:4d}

\subsection{Rank-two spectral decomposition}

Let $e,f$ be vierbeins and $A=e^{-1}f$ satisfy $hA=A^Th$. Define the electromagnetic invariants by $S=-F_{\mu\nu}F^{\mu\nu}/4$ and $P=-F_{\mu\nu}({}^{\star}F)^{\mu\nu}/4$, with indices raised and the Hodge dual taken using $h$ of signature $(-+++)$. A non-null Maxwell field on $h$ determines two orthogonal principal two-planes, one Lorentzian and one Euclidean. Motivated by this spectrum, we restrict the relative vierbein to the sector
\begin{equation}
A=\alpha_tK+\alpha_s(1-K),\qquad K^2=K,\quad \tr K=2,\quad hK=K^Th,
\label{eq:spec4}
\end{equation}
where $\alpha_t,\alpha_s>0$ and the image of $K$ is Lorentzian. The orientation of this plane is an auxiliary variable. Defining
\begin{equation}
y=\frac{\alpha_t}{\alpha_s},\qquad \sigma=y^{d/2},
\end{equation}
we have $A^2/(\det A)^{2/d}=yK+y^{-1}(1-K)$ in both $d=2$ and $d=4$.

\subsection{Elimination of the projector}

For Maxwell theory on $g$, $g^{\mu\nu}=(A^2)^\mu{}_\rho h^{\rho\nu}$ and $\sqrt{-g}=\sqrt{-h}/\det A$. Write $\mathcal L_{\rm Max}$ for the action density per $\sqrt{-h}$. Relative to $\Pi_t=\operatorname{im}K$ and $\Pi_s=\ker K$, decompose $F$ into its two plane components and its mixed component. Weyl invariance gives
\begin{equation}
\mathcal L_{\rm Max}=-\tfrac14\Big[y^2(F^2)_{tt}+(F^2)_{ts}+y^{-2}(F^2)_{ss}\Big],
\label{eq:Lmax4}
\end{equation}
where contractions use $h$ and the mixed term counts both index orders.

\begin{proposition}
\label{prop:K4}
For $S^2+P^2>0$, let $K_*$ project onto the Lorentzian eigenplane of the Maxwell stress tensor formed with $h$. At fixed $y$, $K_*$ is stationary under variations of the projector, with
\begin{equation}
\mathcal L_{\rm Max}\big|_{K_*}=y^2V-\frac{U}{y^2}=\sigma V-\frac{U}{\sigma}.
\label{eq:LK4}
\end{equation}
It is a saddle point for $y\ne1$.
\end{proposition}

\begin{proof}
Choose an $h$-orthonormal frame in which
$F=E\,\theta^0\wedge\theta^1+B\,\theta^2\wedge\theta^3$.
The two eigenvalues of the mixed Maxwell stress tensor are
$\mp\sqrt{S^2+P^2}$, and the eigenspace for the negative eigenvalue is
$\Pi_t=\operatorname{span}(e_0,e_1)$. A tangent variation
$\delta K=[\omega,K_*]$, with $\omega$ $h$-antisymmetric, mixes the two
planes. There are four independent variations, since a boost in $\Pi_t$
and a rotation in $\Pi_s$ preserve $K_*$. The corresponding $\delta g^{\mu\nu}$
has only mixed components. The Maxwell stress tensor evaluated with $g$ has
no mixed components here, so the metric variation of the action vanishes.
Since $S=(E^2-B^2)/2$ and $P^2=E^2B^2$, one has $V=E^2/2$ and $U=B^2/2$.
Substitution in \eqref{eq:Lmax4} gives \eqref{eq:LK4}.

For any candidate plane, let $E_K$ and $B_K$ denote the components of $F$
along the unit area forms of that plane and its orthogonal complement.
Equation~\eqref{eq:Lmax4} yields
\[
\mathcal L_{\rm Max}-S
=\tfrac12\big[(y^2-1)E_K^2+(1-y^{-2})B_K^2\big].
\]
Call the value of this difference at $K_*$ $C$. Rotating $e_1$ towards
$e_2$ through an angle $\theta$ gives $C\cos^2\theta$, whereas boosting
$e_0$ towards $e_2$ with rapidity $\eta$ gives $C\cosh^2\eta$. For
$y\ne1$, $C\ne0$, so these directions have opposite second variations.
\end{proof}

The plane $\operatorname{span}(e_0,e_2)$ gives another stationary
projector at fixed $y$. In this splitting $F$ has only mixed components,
so $E_K=B_K=0$ and the first variation of the displayed quadratic expression
vanishes. At $y=1$ the action is independent of $K$. We select the branch
$K_*$ by alignment with the Maxwell eigenplane. For a null field the
principal-plane construction degenerates.

\subsection{Result}

Adding $I_{\rm grav}=-\int d^4x\,\det f\,\Omega(\sigma)$ on the aligned branch gives
\begin{equation}
\boxed{\;\mathcal L=\sigma V-\frac{U}{\sigma}-\Omega(\sigma),\qquad \Omega'(\sigma)=V+\frac{U}{\sigma^2},\qquad \Omega(\sigma)=\frac{w(\ln\sigma-\gamma)}{\lh}.\;}
\label{eq:4dRT}
\end{equation}
At any regular stationary solution, differentiation gives $\mathcal L_V=\sigma$ and $\mathcal L_U=-1/\sigma$, verifying the self-duality equation \eqref{eq:selfdual}. This is the RT formulation with $e^\varphi=\sigma$ \cite{Russo:2025fuc,Pezhman:2026dsr}.

\begin{proposition}
For the two-dimensional sigma model in \eqref{eq:RT} and the four-dimensional Maxwell seed on the aligned non-null branch, the same potential generates the CH deformation in the variable $\sigma=(\alpha_t/\alpha_s)^{d/2}$,
\begin{equation}
\tilde B(A)=-\frac{w(\ln\sigma-\gamma)}{\lh},\qquad d=2,4.
\end{equation}
\end{proposition}

\paragraph{Born--Infeld.}
Set $\gamma=0$, $w=\cosh x-1$ and $\lh>0$. Equation~\eqref{eq:4dRT} gives $\sigma_*^2=(1+2\lh U)/(1-2\lh V)$ on the real branch $2\lh V<1$. Since $UV=P^2/4$, the reduced Lagrangian is $\mathcal L=\lh^{-1}[1-\sqrt{1-2\lh S-\lh^2P^2}]$. Using $\tr A^2=2(\alpha_t^2+\alpha_s^2)$ and $\det A=\alpha_t^2\alpha_s^2$, the Weyl-invariant interaction reads
\begin{equation}
I^{\rm BI}_{\rm grav}\big|_{\gamma=0}=-\frac{1}{8\lh}\int d^4x\,\det e\,\Big[(\tr A^2)^2-16\det A\Big].
\end{equation}
The determinant interaction studied in \cite{Morone:2024ffm,Babaei-Aghbolagh:2024hti,Brizio:2024arr} gives a scale-dependent parent with a specific choice of sign. With $\alpha_s^2=u$ and $\alpha_t^2=u\sigma$, take $\tilde B=(u\sigma-1)(u-1)/(\lambda u^2\sigma)$. Its magnitude per unit $h$-volume is $\sqrt{|\det(h-g)|}/(\lambda\sqrt{-h})$ for $\lambda>0$. The stationary scale is $u_*=2/(1+\sigma)$. The signed product there gives $-\tilde B(u_*)=(\sigma-1)^2/(4\lambda\sigma)=\Omega_{\rm BI}$ for $\lh=2\lambda$, as in two dimensions.

\paragraph{The family in four dimensions.}
The CH functions in table~\ref{tab:family} also define self-dual electrodynamics \cite{Russo:2024xnh,Russo:2024ptw,Babaei-Aghbolagh:2025uoz}. For $\gamma=0$ the corresponding potential is
\begin{equation}
\Omega_n(\sigma)=\frac{n\sigma+\sigma^{-n}-(1+n)}{n(1+n)\lh},\qquad \sigma=\frac{\alpha_t^2}{\alpha_s^2},
\end{equation}
with the limits at $n=0,-1$ understood. In $d=2k$ a $k$-form component supported entirely on one principal plane would acquire a weight $y^{\pm k}$ in its kinetic term. This suggests $\sigma=y^k$ as a possible variable for higher-form theories. Its use for chiral two-forms in six dimensions requires an independent treatment of the self-duality constraint and the projector equation \cite{Ferko:2024zth,Russo:2025wph}.

%=====================================================================
\section{Causality as geometry of the massive-gravity potential}
\label{sec:causal}

Write $x=\ln\sigma-\gamma$, so $\Omega(\sigma)=w(x)/\lh$. On a regular Legendre branch, $\sigma=\dot\ell(\tau)$ and $\tau=\Omega'(\sigma)$. Hence in both dimensions
\begin{equation}
\sigma\,\Omega_\sigma=\frac{w'(x)}{\lh},\qquad
\sigma^2\,\Omega_{\sigma\sigma}=\frac{w''(x)-w'(x)}{\lh},\qquad
\Omega_{\sigma\sigma}=\frac{d\tau}{d\sigma}=\frac{1}{\ddot\ell}.
\label{eq:dict}
\end{equation}

\paragraph{Stress tensor in gravitational variables.}
In the principal frame the mixed stress tensor has eigenvalues $-E$ and $p$, each with multiplicity $d/2$. In four dimensions the longitudinal pressure is thus $-E$, and $p$ is the transverse pressure. With $E=2\tau\dot\ell-\ell$ and $p=\ell$, the Legendre relations give
\begin{equation}
E=\sigma\Omega_\sigma+\Omega,\qquad p=\sigma\Omega_\sigma-\Omega,\qquad
T^\mu{}_\mu=-d\,\Omega=d\,\tilde B,\qquad r=\frac{E-p}{E+p}=\frac{\Omega}{\sigma\Omega_\sigma}.
\label{eq:Ep}
\end{equation}
The ratio is defined for $E+p>0$.

\begin{proposition}[Geometric form of causality]
\label{prop:causal}
Consider the normalized branch with $\lh>0$, $\tau\ge0$, and a regular Legendre map. The vacuum lies at $\sigma_0=e^\gamma$, with $\tilde B(\sigma_0)=\tilde B'(\sigma_0)=0$ and $\sigma_0^2\Omega''(\sigma_0)=1/\lh$. The RT causality inequalities on this branch correspond to strict concavity $\tilde B''(\sigma)<0$ throughout its domain and $\sigma_0\ge1$.
\end{proposition}

\begin{proof}
On a regular branch the convexity condition $\ddot\ell\ge0$ reduces to $\ddot\ell>0$, equivalent to $\Omega''=-\tilde B''>0$ by \eqref{eq:dict}. Equation~\eqref{eq:norm} fixes the stated vacuum curvature. Since $\Omega'$ increases from zero and $\Omega'=\tau=V+U/\sigma^2\ge0$, one has $\sigma\ge\sigma_0$, with equality at $U=V=0$. Thus $\dot\ell\ge1$ throughout the branch if and only if $\gamma\ge0$. For fixed $U,V\ge0$, the derivative of $\Omega'(\sigma)-V-U/\sigma^2$ is $\Omega''+2U/\sigma^3>0$, so the stationary solution is unique wherever it exists.
\end{proof}

\paragraph{Geometric interpretation.}
In the principal frame the inverse auxiliary metric satisfies $g^{-1}\propto [yK+y^{-1}(1-K)]h^{-1}$. Its null covectors obey $k_0^2=k_\parallel^2+y^{-2}k_\perp^2$, where $k_\parallel=0$ in two dimensions. The transverse speed at fixed auxiliary metric is $1/y=\sigma^{-2/d}$. For $\sigma\ge1$ the corresponding tangent light cone lies inside or on the $h$-cone. Eliminating the auxiliary variables also changes the response to a perturbation. In four dimensions, linearization of self-dual electrodynamics about a constant non-null background gives the two transverse squared speeds \cite{Russo:2025fuc}
\[
A_-=\sigma^{-2},\qquad A_+=\frac{\sigma\Omega''}{\sigma\Omega''+2\Omega'}.
\]
Both are in $(0,1]$ on the regular causal branch. Even for Born--Infeld, where $A_+=A_-=\sigma^{-2}$, the frozen-metric squared speed is $\sigma^{-1}$. For the degenerate ModMax limit, $\sigma=e^\gamma$ is fixed and the causality condition is $\gamma\ge0$ \cite{Bandos:2020jsw,Russo:2025fuc}.

\paragraph{Energy inequalities.}
Convexity and the vacuum conditions imply $\Omega\ge0$ and $\Omega_\sigma\ge0$ on the branch. Equation~\eqref{eq:Ep} then gives $E-p=2\Omega\ge0$ and $E+p=2\sigma\Omega_\sigma\ge0$. The dominant energy condition follows in the principal frame, and $T^\mu{}_\mu=d\tilde B\le0$. For $\sigma>\sigma_0$, strict convexity gives the supporting-line inequality $\Omega(\sigma)<(\sigma-\sigma_0)\Omega_\sigma(\sigma)$, which reproduces the bound in lemma~\ref{lem:causal}. For the family $w_n$ the curvature is $\partial_\sigma^2\tilde B_n=-e^{n\gamma}\sigma^{-n-2}/\lh<0$. These algebraic inequalities do not determine the stability of fluctuations of dynamical gravity.

%=====================================================================
\section{Palatini duals with dynamical gravity}
\label{sec:palatini}

We take $\kappa>0$ and couple the deformed matter to the four-dimensional Einstein--Hilbert action in Palatini form \cite{Morone:2024ffm,Brizio:2024arr},
\begin{equation}
S=\frac{1}{2\kappa}\int d^4x\,\sqrt{-h}\,h^{\mu\nu}R_{\mu\nu}(\Gamma)-\int d^4x\,\sqrt{-g}\,\mathcal V(P)+S_0[g,A_\mu],\qquad P\equiv g^{-1}h.
\label{eq:Spal}
\end{equation}
We take $\Gamma$ to be torsion free and use the symmetric Ricci tensor throughout. Since matter is independent of $\Gamma$, the connection equation fixes $\Gamma$ to the Levi-Civita connection of $h$. The bimetric potential $\mathcal V$ is defined per unit $\sqrt{-g}$. In the sector of interest, $P=A^2$ has positive eigenvalues $p_t,p_s$, each with multiplicity two, and $p_t/p_s=\sigma$. Weyl invariance of the seed matter allows us to eliminate the scale $c=\sqrt{p_tp_s}>0$ of the relative metric, giving
\begin{equation}
\Omega(\sigma)=\ext_c\frac{\mathcal V(c\sqrt\sigma,\,c/\sqrt\sigma)}{c^2}.
\label{eq:parent}
\end{equation}
Parents with the same stationary value $\Omega$ yield the same reduced $h$-frame action on the corresponding branches. Throughout this section $\ext$ denotes evaluation at an admissible stationary point.

\begin{proposition}[Legendre duality]
\label{prop:legendre}
Assume that $P=g^{-1}h$ and $\rho=g^{-1}R(\Gamma)$ act as scalars on the same $g$-orthogonal Lorentzian and Euclidean two-planes, as in the sector considered in \cite{Brizio:2024arr}. Write their eigenvalues as $(p_t,p_t,p_s,p_s)$ and $(\rho_t,\rho_t,\rho_s,\rho_s)$, respectively. On this aligned sector, eliminating $h$ algebraically in \eqref{eq:Spal} gives $S=\int d^4x\sqrt{-g}\,\mathcal L_P(\rho)+S_0[g,A_\mu]$, where
\begin{equation}
\mathcal L_P(\rho_t,\rho_s)=\ext_{p_t,p_s}\Big[\frac{p_s\rho_t+p_t\rho_s}{\kappa}-\mathcal V(p_t,p_s)\Big].
\label{eq:LegendreP}
\end{equation}
On a regular stationary branch this is the Legendre transform of $\mathcal V$ with conjugate variables $(\rho_s/\kappa,\rho_t/\kappa)$.
\end{proposition}

\subsection{Reduction on the aligned sector}
\label{subsec:palatini-derivation}

\begin{proof}
Write $K$ for the projector onto the common Lorentzian two-plane. Then $K^2=K$, $\tr K=2$, and
\[
P=p_tK+p_s(1-K),\qquad \rho=\rho_tK+\rho_s(1-K),\qquad p_t,p_s>0.
\]
It follows that $P^{-1}=p_t^{-1}K+p_s^{-1}(1-K)$, $\det P=p_t^2p_s^2$, and therefore
\[
\sqrt{-h}=\sqrt{-g}\,p_tp_s,\qquad
\tr(P^{-1}\rho)=2\frac{\rho_t}{p_t}+2\frac{\rho_s}{p_s}.
\]
The factor of two is the multiplicity of each eigenvalue. Substitution into the Einstein--Hilbert term gives
\[
\frac{\sqrt{-h}}{2\kappa}h^{\mu\nu}R_{\mu\nu}(\Gamma)
=\sqrt{-g}\,\frac{p_s\rho_t+p_t\rho_s}{\kappa}.
\]
Varying the two algebraic eigenvalues yields
\[
\frac{\rho_s}{\kappa}=\frac{\partial\mathcal V}{\partial p_t},\qquad
\frac{\rho_t}{\kappa}=\frac{\partial\mathcal V}{\partial p_s},
\]
which are the stationarity conditions in \eqref{eq:LegendreP}. A nonsingular Hessian of $\mathcal V$ gives a smooth local inverse on the positive-eigenvalue branch. The reduction assumes the common two-planes throughout.
\end{proof}

\subsection{Three parents}

\paragraph{Bilinear parent.}
$\mathcal V=-\lambda^{-1}(p_t-1)(p_s-1)$ gives $p_{t,s}=1-\lambda\rho_{t,s}/\kappa$ on the branch $p_t,p_s>0$ and $\mathcal L_P=(\rho_t+\rho_s)/\kappa-\lambda\rho_t\rho_s/\kappa^2$. This is the eigenvalue form of Eddington-inspired Born--Infeld gravity \cite{Vollick:2003qp,Banados:2010ix,BeltranJimenez:2017doy}, as found in \cite{Morone:2024ffm,Brizio:2024arr}. By \eqref{eq:parent} it reproduces $\Omega_{\rm BI}$ with $\lh=2\lambda$. Here and in the EiBI comparison we set $\gamma=0$.

\paragraph{Weyl-invariant parent.}
For $\mathcal V=p_tp_s\,\Omega(p_t/p_s)$, the FKMY choice, scale stationarity at $\Omega\ne0$ gives
\begin{equation}
\mathcal L_P=\ext_\sigma\frac{\big(\sigma^{-1/2}\rho_t+\sigma^{1/2}\rho_s\big)^2}{4\kappa^2\,\Omega(\sigma)}.
\end{equation}
The reduced density $\sqrt{-g}\,\mathcal L_P$ is Weyl invariant in $g$, since $\mathcal L_P$ is homogeneous of degree two in $\rho$. At fixed curvature the stationary ratio is independent of $\lh$ because $\Omega=w/\lh$. On a regular branch with $w\ne0$, the positive stationary scale $c=(\sigma^{-1/2}\rho_t+\sigma^{1/2}\rho_s)/(2\kappa\Omega)$ is proportional to $\lh$ and tends to zero as $\lh\to0$. There is no Einstein--Hilbert term in this branch. At $w=0$ the undivided scale equation instead requires $\sigma^{-1/2}\rho_t+\sigma^{1/2}\rho_s=0$.

\paragraph{Unimodular parent.}
$\mathcal V=p_tp_s\,\Omega(p_t/p_s)+\mu(p_tp_s-1)^2$ with $\mu\to\infty$ imposes $\sqrt{-g}=\sqrt{-h}$ and leaves $\Omega$ unchanged by \eqref{eq:parent}. With $p_t=e^{s/2}$, $p_s=e^{-s/2}$ and $s=\ln\sigma$,
\begin{equation}
\boxed{\;\mathcal L_P=\ext_s\Big[\frac{e^{-s/2}\rho_t+e^{s/2}\rho_s}{\kappa}-\frac{w(s-\gamma)}{\lh}\Big],\qquad
\frac{e^{s/2}\rho_s-e^{-s/2}\rho_t}{2\kappa}=\frac{w'(s-\gamma)}{\lh}.\;}
\label{eq:LP}
\end{equation}
This one-variable Legendre transform holds for the whole family. The physical metric is a curvature-dependent unimodular squeeze of the auxiliary one, $h=g\,[e^{s/2}K+e^{-s/2}(1-K)]$, with $s$ fixed algebraically by $R_{\mu\nu}(\Gamma)$.

\subsection{Covariant form, \texorpdfstring{root-$\TTb$}{root-TTbar} limit and expansion}

Let $\mathcal R=g^{\mu\nu}R_{\mu\nu}(\Gamma)$ and $\mathcal Q=4R_{\mu\nu}R^{\mu\nu}-\mathcal R^2$, with indices raised by $g$. For the doubly degenerate spectrum,
\begin{equation}
\Sigma\equiv\frac{\rho_t+\rho_s}{\kappa}=\frac{\mathcal R}{2\kappa},\qquad
D\equiv\frac{\rho_s-\rho_t}{\kappa}=\frac{\sqrt{\mathcal Q}}{2\kappa},
\end{equation}
where the square root corresponds to the ordering $\rho_s>\rho_t$.

\paragraph{Root-$\TTb$ limit.}
At fixed finite curvature and $\gamma$, the stationary branch through $s=\gamma$ satisfies $s=\gamma+O(\lh)$ because $w'(0)=0$ and $w''(0)=1$. Hence $w(s-\gamma)/\lh=O(\lh)$ and
\begin{equation}
\mathcal L_P\to\frac{1}{2\kappa}\Big[\mathcal R\cosh\frac\gamma2+\sinh\frac\gamma2\sqrt{4R_{\mu\nu}R^{\mu\nu}-\mathcal R^2}\Big].
\end{equation}
For the chosen ordering this is the positive-square-root branch of the root-$\TTb$ Palatini action of \cite{Brizio:2024arr}, which also has a unimodular deformation matrix.

\paragraph{Weak-curvature expansion.}
At $\gamma=0$, with $w=\tfrac12x^2+w_3x^3+\dots$ (appendix~\ref{app:exp}),
\begin{equation}
\mathcal L_P=\frac{\mathcal R}{2\kappa}+\frac{\lh}{32\kappa^2}\,\mathcal Q+\frac{\lh^2}{256\kappa^3}\Big[\mathcal R\,\mathcal Q-4w_3\,\mathcal Q^{3/2}\Big]+\mathcal O(\lh^3),\qquad w_3=\frac{1-n}{6}.
\label{eq:LPexp}
\end{equation}
The non-polynomial term $\mathcal Q^{3/2}$ is the gravitational counterpart of the odd flow coefficient $\hat C_1\propto n-1$ in \eqref{eq:Chat}; it vanishes within the finite-$n$ family precisely at $n=1$ (generalized Born--Infeld).

\paragraph{Comparison with EiBI.}
At first order, the bilinear parent gives $-\lambda\rho_t\rho_s/\kappa^2$, while the unimodular one gives $\lh D^2/8=\lh[(\rho_t+\rho_s)^2-4\rho_t\rho_s]/(8\kappa^2)$. With $\lh=2\lambda$ the $\rho_t\rho_s$ terms coincide, and the two frames differ by an $\mathcal R^2$ term. For Born--Infeld matter both parents give the same reduced $h$-frame action. Their curvature actions in the $g$ frame differ.

\subsection{A generalized EiBI parent and a closed-form family}
\label{sec:geibi}

The bilinear parent is special to Born--Infeld, but its structure generalizes. Writing $c=\sqrt{p_tp_s}$ and $\sigma=p_t/p_s$, it reads $\mathcal V_{\rm BI}=-\lambda^{-1}(c^2-2c\cosh\tfrac{\ln\sigma}2+1)$, which is quadratic in $c$. For an arbitrary potential we therefore consider
\begin{equation}
\mathcal V=-\frac{1}{\lambda_P}\Big(p_tp_s-2\sqrt{p_tp_s}\;G(\sigma)+1\Big),\qquad G(\sigma)=\sqrt{1+\lambda_P\,\Omega(\sigma)},
\label{eq:geibiV}
\end{equation}
with $\lambda_P>0$ and $1+\lambda_P\Omega>0$. With $t=1/c$, $\mathcal V/c^2=-\lambda_P^{-1}(1-2Gt+t^2)$ is extremal at $t=G$, where it equals $\Omega(\sigma)$. Hence, by \eqref{eq:parent}, \eqref{eq:geibiV} is a parent of $\Omega$ on this domain. It has $\mathcal V=0$ at the vacuum $p_t=p_s=1$ when $\gamma=0$. Let $a=\rho_t/\kappa$, $b=\rho_s/\kappa$ and $M(\sigma)=a\sigma^{-1/2}+b\sigma^{1/2}$. Then $p_s\rho_t+p_t\rho_s=\kappa\,cM$, and the extremum over $c$ in \eqref{eq:LegendreP} is at $c=G-\tfrac{\lambda_P}{2}M$. This gives
\begin{equation}
\mathcal L_P=\frac{1}{\lambda_P}\Big[1-\ext_\sigma\,\Xi(\sigma)^2\Big],\qquad \Xi(\sigma)=\sqrt{1+\lambda_P\Omega(\sigma)}-\frac{\lambda_P}{2}\big(a\sigma^{-1/2}+b\sigma^{1/2}\big).
\label{eq:geibiL}
\end{equation}
We require $\Xi(\sigma_*)=c_*>0$. At $\gamma=0$, for $\Omega_{\rm BI}$ and $\lambda_P=\lh/2$, $\Xi=\tfrac12[\sigma^{1/2}(1-\lambda_Pb)+\sigma^{-1/2}(1-\lambda_Pa)]$, so on the branch $1-\lambda_Pa,1-\lambda_Pb>0$ one has $\ext_\sigma\Xi^2=(1-\lambda_Pa)(1-\lambda_Pb)$ and $\mathcal L_P=a+b-\lambda_Pab$. This is exactly the bilinear (EiBI) result.

\paragraph{Cubic curvature term.}
At $\gamma=0$, write $u=e^{x/2}$ and
$w(x)=\tfrac12x^2+w_3x^3+O(x^4)$. For $\lambda_P=\lh/2$,
\[
G(e^x)=\sqrt{1+\frac{w(x)}2}
=1+\frac{x^2}{8}+\frac{w_3x^3}{4}+O(x^4),\qquad
\Xi(x)=G(e^x)-\frac{\lh}{4}(ae^{-x/2}+be^{x/2}).
\]
Treating $a,b$ as first order in curvature, we expand about $\Xi=1$ at zero curvature. On this branch $\partial_x\Xi=0$ gives
\[
x_* =\frac{\lh}{2}(b-a)
-\frac{\lh^2}{8}(a-b)\big[(a+b)+6w_3(a-b)\big]
+O(R^3).
\]
Substitution into $(1-\Xi^2)/\lambda_P$ yields
\[
\mathcal L_P=a+b-\frac{\lh}{2}ab
+\frac{w_3\lh^2}{8}(a-b)^3+O(R^4).
\]
For $\rho_s>\rho_t$, $a+b=\mathcal R/(2\kappa)$ and
$a-b=-\sqrt{\mathcal Q}/(2\kappa)$, with
$\mathcal Q=4R_{\mu\nu}R^{\mu\nu}-\mathcal R^2$. Thus
\[
\mathcal L_P\supset-\frac{w_3\lh^2}{64\kappa^3}\mathcal Q^{3/2}
=-\frac{(1-n)\lh^2}{384\kappa^3}\mathcal Q^{3/2},
\qquad w_3=\frac{1-n}{6}.
\]
The unimodular parent gives the same cubic term in $\mathcal Q^{3/2}$, as seen from \eqref{eq:LPexp}. The two parents have different analytic curvature terms.

A closed form for the stationary value is available when $G$, as a function of $u=\sigma^{1/2}$, is a linear combination of $u$, $u^{-1}$ and a constant. On the branch where the coefficients $A,B$ are positive, $\Xi=A u+B u^{-1}+C$ has the stationary value $C+2\sqrt{AB}$. At $\gamma=0$ the conditions $G(1)=1$ and $G'(1)=0$ give $G=1+p\,(u+u^{-1}-2)$. The normalization $w''(0)=1$ then fixes $\lambda_P=p\lh$.

\begin{proposition}[A closed-form Palatini family]
\label{prop:wbeta}
Set $\gamma=0$, take $\lh>0$ and $p>0$, and define $\beta=4p-2$. Write
\begin{equation}
w_\beta(x)=(\cosh x-1)+\beta\Big(\cosh\frac x2-1\Big)^2,\qquad
\Omega_\beta(\sigma)=\frac{2(\sigma-1)^2+\beta(\sqrt\sigma-1)^4}{4\lh\,\sigma}.
\label{eq:wbeta}
\end{equation}
\begin{enumerate}
\item[(i)] $w_\beta(0)=w_\beta'(0)=0$, $w_\beta''(0)=1$, and $w_\beta(-x)=w_\beta(x)$. Born--Infeld is $\beta=0$.
\item[(ii)] With $\lambda_P=p\lh$ and $\lambda=\lh/2$, the Palatini dual \eqref{eq:geibiL} is
\begin{equation}
\begin{gathered}
\boxed{\mathcal L_P=\frac1\lambda\Big[1-E^2-\frac\beta2\,(1-E)^2\Big]},\\
E=\sqrt{(1-\lambda a)(1-\lambda b)}
=\Big[\det\Big(\delta-\frac\lambda\kappa\,g^{-1}R(\Gamma)\Big)\Big]^{1/4},
\end{gathered}
\label{eq:LPbeta}
\end{equation}
on the branch $\lambda a<1$, $\lambda b<1$ and $1-2p+2pE>0$. For $\beta>0$ the last inequality requires $E>\beta/(\beta+2)$. The determinant expression uses the doubly degenerate spectrum. The ordering $b\ge a$ selects $u_*\ge1$ when matching to the causal matter branch.
\item[(iii)] The RT causality conditions hold on the entire $x\ge0$ branch if and only if $\beta\ge0$.
\end{enumerate}
\end{proposition}

\begin{proof}
(i) Let $c_x=\cosh\frac x2-1$. Since $\cosh x-1=2c_x(c_x+2)$, $G=1+2p\,c_x$ gives
$G^2-1=4p\,c_x+4p^2c_x^2$. Since $G^2=1+\lambda_P\,w/\lh$, with $\lambda_P=p\lh$ we get $w=(G^2-1)/p=4c_x+4pc_x^2=(\cosh x-1)+(4p-2)c_x^2$. Moreover $c_x=x^2/8+\mathcal O(x^4)$, so $w_\beta=\tfrac12x^2+\mathcal O(x^4)$. Evenness is manifest; in the language of \cite{Babaei-Aghbolagh:2026vkm} the potential is invariant under $\varphi\to-\varphi$.

(ii) With $u=\sigma^{1/2}$,
\begin{equation}
\Xi=(1-2p)+p\Big[u\,(1-\lambda b)+u^{-1}(1-\lambda a)\Big],
\end{equation}
which is stationary at $u^2=(1-\lambda a)/(1-\lambda b)$. The ordering $b\ge a$ gives $u\ge1$ on the matter branch connected to the vacuum. At this stationary point the scale is $c_*=\Xi_*=1-2p+2pE$. Its positivity gives the last inequality in (ii). Then $1-\Xi_*^2=4p(1-E)-4p^2(1-E)^2$, and division by $\lambda_P=2p\lambda$ gives \eqref{eq:LPbeta}.

(iii) Using $(\cosh\frac x2-1)^2=\tfrac12(\cosh x+1)-2\cosh\frac x2+1$,
\begin{equation}
w_\beta=\Big(1+\frac\beta2\Big)\cosh x-2\beta\cosh\frac x2+\frac{3\beta}{2}-1,\qquad
w_\beta'=\sinh\frac x2\Big[(2+\beta)\cosh\frac x2-\beta\Big].
\end{equation}
With $v=e^{-x/2}\in(0,1)$ for $x>0$,
\begin{equation}
e^{-x/2}\,\big(w_\beta''-w_\beta'\big)=f(v)\equiv\Big(1+\frac\beta2\Big)v^3-\frac{3\beta}{4}v^2+\frac\beta4.
\end{equation}
If $\beta<0$, then $f(v)\to\beta/4<0$ as $v\to0$, so $w''-w'<0$ at large $x$ and causality is violated. If $\beta=0$, $f=v^3>0$. If $\beta>0$, then $f(1)=1$ and $f$ has a single interior critical point at $v_*=\beta/(2+\beta)$, with
\begin{equation}
f(v_*)=\frac\beta4\Big[1-\Big(\frac{\beta}{2+\beta}\Big)^2\Big]>0.
\end{equation}
For $\beta\ge0$, both $w_\beta''-w_\beta'$ and $w_\beta'$ are positive for $x>0$, since $(2+\beta)\cosh(x/2)-\beta\ge2$. Proposition~\ref{prop:causal} then gives (iii).
\end{proof}

\paragraph{Gravitational and matter descriptions.}
The corresponding Weyl-invariant massive-gravity actions are
\begin{align}
d=2:&\quad I_{\rm grav}=-\frac{1}{4\lh}\int d^2x\,\det e\Big[2\big((\tr A)^2-4\det A\big)+\beta\big(\tr A-2\sqrt{\det A}\big)^2\Big],\\
d=4:&\quad I_{\rm grav}=-\frac{1}{4\lh}\int d^4x\,\det e\Big[2(\alpha_t^2-\alpha_s^2)^2+\beta(\alpha_t-\alpha_s)^4\Big],
\end{align}
where in $d=4$ $(\alpha_t-\alpha_s)^2=\tfrac14(\tr A)^2-4\sqrt{\det A}$. Since $w_\beta$ is even, $w_3=0$, and therefore $\hat C_1=0$ and no $\mathcal Q^{3/2}$ term appears. The flow is even in $\rho$, with
\begin{equation}
\partial_{\lh}\mathcal L=X\Big[\frac14-\Big(\frac14+\frac{3\beta}{64}\Big)\rho^2+\mathcal O(\rho^4)\Big]\qquad(d=2),
\end{equation}
A polynomial in $X,Y$ of the required homogeneity must be linear in $X,Y$. By \eqref{eq:flow} its constant coefficient in $\mathfrak F$ fixes $w'^2=2w+k w^2$ for some constant $k$, hence $w''=1+kw$. For $\beta>0$ the two distinct $\cosh$ terms in $w_\beta$ rule out this equation. At $\beta=0$ one recovers the polynomial Born--Infeld flow. The matter equation \eqref{eq:4dRT}, expressed in $u=\sigma^{1/2}$, is the quartic
\begin{equation}
4\lh\,(u^4V+U)=(u^2-1)\Big[(2+\beta)u^2-2\beta u+(2+\beta)\Big].
\end{equation}
For $\beta=0$ this gives the Born--Infeld solution. For $\beta\ge0$, $\Omega_\beta'(\sigma)$ increases from zero at $\sigma=1$ to $(2+\beta)/(4\lh)$ as $\sigma\to\infty$. Hence a finite solution $u\ge1$ exists for $U,V\ge0$ precisely when $4\lh V<2+\beta$, and it is unique by Proposition~\ref{prop:causal}. For $\beta>0$ this root admits a radical representation. The only potential shared by the two families is Born--Infeld: evenness of $w_\beta$ requires $w_3=(1-n)/6=0$ in the $w_n$ family, and $w_1=\cosh x-1$ fixes $\beta=0$.

%=====================================================================
\section{Discussion}
\label{sec:disc}

The normalized potential $w_n$ connects the two-dimensional massive-gravity construction to four-dimensional self-dual electrodynamics. The same function fixes the weak-field flow coefficients and the dependence of the gravitational action on the ratio of eigenvalues. The combination $w_n''-w_n'=e^{-nx}$ is proportional to $\Omega''(\sigma)$ with a positive factor for $\lh>0$. On the branch with $\gamma\geq0$, this gives the convexity condition of RT and puts the auxiliary matter cone inside the physical light cone.

The four-dimensional reduction selects a specific stationary projector. A spatial rotation and a boost away from the Maxwell eigenplane change the action in opposite directions at fixed $y\ne1$. Recovering the CH Lagrangian therefore requires specifying the eigenplane branch. The null-field sector calls for a separate construction because its stress tensor lacks the two distinct eigenvalues used here. Extending the argument to chiral $(k-1)$-forms in $d=2k$ would also require handling their self-duality constraints \cite{Ferko:2024zth,Russo:2025wph,Brizio:2026ynw}.

The choice of parent matters once the physical metric is dynamical. At $\gamma=0$ the unimodular and generalized EiBI parents give the same coefficient of $\mathcal Q^{3/2}$ for $w_n$, although their quadratic curvature terms differ. For the even family $w_\beta$ the odd term vanishes, and the generalized EiBI parent gives an explicit Palatini action on its admissible branch. Born--Infeld is the common member of the two displayed families. These conclusions use the aligned-spectrum ansatz. Extending the Legendre map beyond that sector and analyzing fluctuations of the coupled fields remain open problems.

In two dimensions, the gravitational description also raises questions about the Maillet structure of the deformed sigma models \cite{Baglioni:2026mii} and the holographic mixed boundary conditions associated with the flows \cite{Ran:2025xyz}. At the quantum level, a counterpart of the stochastic path integral for $\TTb$ \cite{Tolley:2019nmm, Li:2026ecl} would have to specify a measure for the auxiliary fields and a prescription for the non-polynomial stress-tensor operators of section~\ref{sec:flow}.

\begin{acknowledgments}
We are grateful to  Bin Chen,  Jorge G. Russo, Dmitri Sorokin, and Roberto Tateo for their interest in this work and the fruitful discussions that followed. The work of H.B.-A. was conducted as part of the PostDoc Program on {\it Exploring TT-bar Deformations: Quantum Field Theory and Applications,} sponsored by Ningbo University. S. He was supported by NSFC Grants No.~12475053, 12235016 and 12588101.
\end{acknowledgments}

%=====================================================================
\appendix

\section{Weak-curvature expansion of the unimodular Palatini action}
\label{app:exp}

At $\gamma=0$, write the functional in \eqref{eq:LP} as $F(s)=\Sigma\cosh(s/2)+D\sinh(s/2)-w(s)/\lh$. At fixed $\Sigma,D$ we expand about the vacuum $s=0$,
\begin{equation}
F=\Sigma+\frac D2s+\frac\Sigma8s^2+\frac{D}{48}s^3+\mathcal O(s^4)
-\frac{1}{\lh}\Big(\frac{s^2}{2}+w_3s^3+\mathcal O(s^4)\Big).
\end{equation}
The stationary point is $s_*=\tfrac{\lh}{2}D+\lh^2\big(\tfrac{\Sigma D}{8}-\tfrac{3w_3D^2}{4}\big)+\mathcal O(\lh^3)$. Evaluating $F$ there, the leading quadratic part gives $\lh D^2/8$. The terms $\Sigma s^2/8$ and $-w_3s^3/\lh$, evaluated at $s=\lh D/2$, give $\lh^2(\Sigma D^2-4w_3D^3)/32$, while $Ds^3/48$ is $\mathcal O(\lh^3)$. Substituting $\Sigma=\mathcal R/(2\kappa)$ and $D=\sqrt{\mathcal Q}/(2\kappa)$ gives \eqref{eq:LPexp}.

%================================================================

\ifjhep\bibliographystyle{JHEP}\else\bibliographystyle{jhepfallback}\fi
\bibliography{references}

\end{document}